\documentclass[11pt]{amsart}
\usepackage{amsmath,amssymb,amsthm}
\usepackage[hidelinks]{hyperref}
\hypersetup{
  pdftitle={Optimal adaptive queries for weighted threshold insertion},
  pdfauthor={Dimitar Vagalinski},
  pdfsubject={Exact minimax regret for insertion into a sorted list},
  pdfkeywords={adaptive queries, minimax regret, information-based complexity}
}
\calclayout
\newcommand{\sectionbreakifneeded}{\par\ifdim\pagetotal>.74\textheight\newpage\fi}
\newtheorem{theorem}{Theorem}[section]
\newtheorem{lemma}[theorem]{Lemma}
\newtheorem{proposition}[theorem]{Proposition}
\theoremstyle{definition}
\newtheorem{example}[theorem]{Example}
\newcommand{\E}{\mathbb E}
\newcommand{\pos}[1]{(#1)_+}
\newcommand{\floor}[1]{\left\lfloor #1\right\rfloor}

\title[Adaptive queries for weighted threshold insertion]
  {Optimal adaptive queries for\\ weighted threshold insertion}
\author{Dimitar Vagalinski}
\date{27 December 2026}

\begin{document}
\begin{abstract}
A reader inspects \(K\) entries of a sorted list of length \(n\)
before learning which threshold to insert. Each misplaced entry costs
its distance from the threshold times a weight that halves at each rank.
We determine the exact minimax regret for deterministic queries, both
with and without randomization of the insertion slot. For \(2\le K<n\),
two rounds of queries are necessary and sufficient. For \(1\le K<n\),
the possible first queries of an optimal reader are precisely the ranks
at most \(K\) of the same parity as \(K\). Relative to the best fixed
query set, the supremum of the fractional saving is \(4/13\) for
deterministic insertion and \(2/5\) for randomized insertion. Neither
supremum is attained. Randomizing the queries strictly improves on
randomizing the slot alone when \(1\le K<n\). We determine the fully
randomized value for two prices and one query.
\end{abstract}
\maketitle

\section{Introduction}

A list of prices is known to be sorted. A reader can inspect a few
prices now and must later decide where a new price belongs. Inspecting
the first entries looks attractive when mistakes there are the most
expensive. Yet the second price puts an upper bound on the first. If
that bound is small enough, the reader can spend a query elsewhere.

Let \(0\le a_1\le\cdots\le a_n\le 1\), where \(n\ge1\). A query at rank
\(i\) reveals \(a_i\) exactly. After \(K\) queries, a threshold
\(t\in[0,1]\) is revealed. Choosing slot \(j\in\{0,\ldots,n\}\) places
\(t\) after the first \(j\) entries and incurs loss
\begin{equation}\label{eq:cost}
 c_a(j,t)=\sum_{i\le j}\lambda_i\pos{a_i-t}
            +\sum_{i>j}\lambda_i\pos{t-a_i},
 \qquad \lambda_i=2^{-(i+1)},
\end{equation}
where \(x_+=\max\{x,0\}\). A reader who knows the entire list can
achieve zero loss, so the loss is also the regret. Moving from slot
\(i-1\) to slot \(i\) changes the loss by \(\lambda_i(a_i-t)\). A slot
therefore has zero loss when it separates the entries below \(t\)
from those above it.

\subsection{Three prices and two queries}
Suppose only one price is hidden and its neighbors restrict it to
\([\ell,h]\). A deterministic reader can treat it as the midpoint,
giving worst loss \(\lambda_i(h-\ell)/2\). At the midpoint threshold
the two possible endpoint prices force this bound. Hence the best
fixed pair of queries for three prices is \(\{1,2\}\), with regret
\(1/32\).

Now read \(a_2=v\) first. Leaving \(a_1\) hidden costs at most \(v/8\).
Leaving \(a_3\) hidden costs at most \((1-v)/32\). Query \(a_3\)
when \(v<1/5\) and \(a_1\) otherwise. The two bounds agree at \(1/5\),
so the worst loss falls to \(1/40\), a reduction of one fifth.

For the matching lower bound, answer both queries from \((0,1/5,2/5)\). The missed price can range between its neighbors,
using \(0\) and \(1\) at the boundaries. The three possible widths are
\(1/5,2/5,4/5\), in rank order. Each gives worst loss \(1/40\) because
the hidden price can be either endpoint without changing the answers.

\subsection{Model and main results}
A deterministic reader chooses each new index from the indices and
values observed so far. The slot rule uses this transcript and \(t\).
We allow \(0\le K\le n\) distinct queries. A strategy using fewer can
always ignore additional observations. Define
\[
 A(n,K)=\inf_{\pi}\ \sup_{a,t}\ c_a\bigl(j_\pi(a,t),t\bigr)
\]
for deterministic queries and a deterministic slot, where
\(j_\pi(a,t)\) is the slot that strategy \(\pi\) chooses from its
transcript on \(a\) and from \(t\). Write \(A^*(n,K)\) for the value
when the queries are still deterministic but the slot may be drawn from
a distribution depending on the transcript and on \(t\), and the loss
is replaced by its expectation. In both games the reader has no
information about \(t\) during the queries. In all randomized games the
pair \((a,t)\) is fixed independently of the random choices.

For integers \(m\ge0\), put
\[
 U(m)=\frac{1-2^{-m}}{6-4\cdot 2^{-m}},\qquad
 U^*(m)=\frac{1-2^{-m}}{8},\qquad
 s_m=\floor{\frac{2^m}{3}} .
\]
The functions \(U\) and \(U^*\) give the respective costs of leaving \(m\) prices
unobserved on the unit interval. The integer \(s_m\) will arise from
summing the contributions of alternate ranks.

\begin{theorem}\label{thm:main}
For either \((H,V)=(A,U)\) or \((H,V)=(A^*,U^*)\), the minimum is
attained. We have \(H(n,n)=0\), and for \(0\le K<n\),
\begin{equation}\label{eq:main}
 \frac{1}{H(n,K)}=\frac{2^K}{V(n-K)}+\frac{s_K}{V(1)} .
\end{equation}
For \(1\le K<n\), the possible first queries of optimal readers are
exactly
\[
 P=\{i\in\{1,\ldots,K\}: i\equiv K\pmod 2\}.
\]
An optimal reader can query \(P\) in any order, then choose all
remaining queries at once.
\end{theorem}

The first term in \eqref{eq:main} is the reciprocal of the regret incurred
by reading the first \(K\) prices. The second term measures the gain from
adaptation in the same units.

The proof uses the same weighted path twice.
In the upper bound, the reader uses the observed prices to select
one block it can afford to leave unread. In the lower bound, a
recursion for maximum-weight independent sets on the path yields
answers that force every reader to miss a block of at least the claimed cost.

Section~\ref{sec:comparison} compares full adaptation with the best
fixed set of queries and with adapting only the last two queries.
Section~\ref{sec:random} shows why a random choice of queries can
improve even on \(A^*\), and determines the value for two prices and
one query.

\subsection{Related work}
The distinction between fixed and adaptive information also arises
in the approximation of linear operators from linear measurements.
Novak~\cite{Novak1995} bounded the advantage of adaptive over
nonadaptive methods in optimal recovery on nonsymmetric convex
classes of functions. Krieg, Novak and Ullrich~\cite{KNU} study how
adaptation and randomization affect approximation on convex sets.
For bounded linear operators between real Banach spaces and convex
input sets with bounded image, Krieg, Novak and
Ullrich~\cite[Theorem~1.1]{KNU2} bound the infimal worst-case
error of continuous affine algorithms of rank
at most \(2q-1\) by \(27q\) times the minimal error using \(q\)
adaptive deterministic or randomized continuous linear measurements.
Our information consists of coordinate queries and the decision is
an insertion slot chosen after the threshold is known.

For integration of nondecreasing functions from \([0,1]\) to
\([0,1]\) with \(f(0)=0\) and \(f(1)=1\), Novak~\cite[Section~1]{Novak}
attributes to Kiefer~\cite{Kiefer} the worst-case optimality of the
equally spaced trapezoidal rule among deterministic methods with
the same number of evaluations. For randomized integration,
Novak~\cite[Theorems~1--3]{Novak} shows that adaptation improves
the optimal order of worst-case expected absolute error from
\(q^{-1}\) to \(q^{-3/2}\), where \(q\) counts function evaluations.

In our model deterministic adaptation helps whenever \(2\le K<n\).
When \(K=n-1\ge2\), the same gain occurs for a linear target. With
\(n-1\) deterministic coordinate queries, the minimax absolute error
for estimating \(\sum_i\lambda_i a_i\) equals \(A(n,n-1)\) for adaptive
queries and the best fixed-set regret for fixed queries.
Indeed, if rank \(i\) is hidden in \([\ell,h]\), the possible sums
form an interval of length \(\lambda_i(h-\ell)\). Its midpoint
has worst-case error \(\lambda_i(h-\ell)/2\), exactly the
deterministic insertion regret for that transcript.
Gaillard, Gerchinovitz and de Montbrun~\cite{GGM} use sequential
evaluations to approximate a monotone function in \(L^p\). In the
present problem, a single threshold can expose uncertainty in only
one part of the list. In sorting under uncertainty, Halld\'orsson
and de Lima~\cite{HL} study the cost of queries that resolve uncertain
values sufficiently to order the items. Erlebach, Hoffmann and
de Lima~\cite{EHL} aim to minimize the number of rounds when several
such queries are made in parallel. Our ranks are given in
advance, and the query budget is fixed.

\sectionbreakifneeded
\section{The cost of an unread interval}\label{sec:run}

Fix the transcript of a deterministic reader. Every sorted list agreeing
with the observations produces the same transcript, by induction on the
queries. We may therefore optimize the slot separately for each transcript
and threshold. Write \(a_0=0\) and \(a_{n+1}=1\), and treat these two
boundary values as known. A \emph{run} is a maximal interval of
unqueried indices. The value interval of the run \(\{i+1,\ldots,i+m\}\)
is \((a_i,a_{i+m+1})\), and its boundary slots are \(i\) and \(i+m\).

\begin{lemma}\label{lem:run}
Let \(V\in\{U,U^*\}\), and let \(\mathcal C\) be the set of sorted lists
that agree with the transcript. Let \(\sigma\) range over point masses on
slots when \(V=U\) and over all probability distributions on slots when
\(V=U^*\). Then
\begin{equation}\label{eq:run}
 \sup_{t\in[0,1]}\ \min_{\sigma}\ \max_{x\in\mathcal C}\
 \E_{j\sim\sigma}\,c_x(j,t)
 =\max_{\text{runs } \{i+1,\ldots,i+m\}}
       2^{-i}(a_{i+m+1}-a_i)V(m),
\end{equation}
where an empty maximum is zero. For any one run, two completions that set
the entire run to its lower or upper endpoint already force its term.
\end{lemma}

\begin{proof}
The open value intervals of distinct runs are disjoint. If \(t\)
lies in none of them, a zero-loss slot is known, including when
\(t\) equals an observed value. Otherwise, write
\(t=\ell+(h-\ell)\theta\) in the unique such interval \((\ell,h)\).
Moving a slot outside that run to its nearest boundary can only reduce
the loss. For slots in the run, including its boundaries, all charges
come from that run. Normalizing the prices to \([0,1]\) and indexing
them from \(1\) multiplies the normalized loss by \(2^{-i}(h-\ell)\)
when we return to the original coordinates.

For a normalized run of length \(m\), let
\[
 W=\sum_{r=1}^m\lambda_r=\frac{1-2^{-m}}{2},\qquad
 L_j=\sum_{r=1}^j\lambda_r,\qquad R_j=W-L_j .
\]
The constant lists of ones and zeros cost \(L_j(1-\theta)\) and
\(R_j\theta\), respectively. No list costs more than their maximum.
Indeed, if \(q\) entries are strictly below \(\theta\), then a slot
\(j\ge q\) can be charged only on the left, and a slot \(j\le q\)
only on the right.

\smallskip\noindent\emph{Deterministic slot.}
For \(L_j/W\le\theta\le L_{j+1}/W\), the best worst loss is
\[
 \min\{R_j\theta,\ L_{j+1}(1-\theta)\}.
\]
Among slots up to \(j\) the first expression is optimal, and among
the remaining slots the second is optimal. The two lines cross in
this interval, since their order reverses at the endpoints. Hence
the maximum over thresholds is
\[
 \max_{0\le j<m}\left(\frac1{R_j}+\frac1{L_{j+1}}\right)^{-1}
 =\left(\frac1W+4\right)^{-1}=U(m).
\]
The maximum occurs at \(j=0\) because \(L_1=1/4\), while for \(j\ge1\)
we have \(R_j<1/4\) and \(L_{j+1}\le W\).

\smallskip\noindent\emph{Randomized slot.}
For a random slot \(J\), put \(X=\E L_J\). The two constant lists
give expected losses \(X(1-\theta)\) and \((W-X)\theta\). Their
maximum is at least \(W\theta(1-\theta)\). Choose adjacent slots
\(j,j+1\) bracketing \(W\theta\) in the sequence of prefix weights,
and mix them so that \(X=W\theta\). If \(q\le j\), both slots can
incur charges only on the left. If \(q\ge j+1\), both can incur
charges only on the right. Either way the mean loss is at most
\(W\theta(1-\theta)\). Maximizing at \(\theta=1/2\) gives \(W/4=U^*(m)\).
\end{proof}

\sectionbreakifneeded
\section{Two rounds suffice}\label{sec:proof}

Lemma~\ref{lem:run} proves Theorem~\ref{thm:main} for \(K=0,n\).
Fix \(1\le K<n\) and set \(m=n-K\). Treat each of the first \(K\)
ranks as a singleton block and the remaining ranks as one tail block
\(T=\{K+1,\ldots,n\}\). In the upper bound we query \(T\) by reading
\(a_{K+1}\).
For either slot rule, the reciprocals of the block costs at unit width are
\begin{equation}\label{eq:b}
 b_i=\frac{2^{i-1}}{V(1)}\quad(1\le i\le K),\qquad
 b_T=\frac{2^K}{V(m)}.
\end{equation}
They increase strictly along the path of blocks since \(V(m)<2V(1)\).
A block \(i\) of width \(\Delta\) left as a run costs \(\Delta/b_i\).

\subsection{Which block to leave unread}
Take alternate blocks from the right and define
\[
 J=\{T\}\cup\bigl(\{1,\ldots,K\}\setminus P\bigr),
 \qquad D=\left(\sum_{i\in J}b_i\right)^{-1}.
\]
For the singleton blocks in \(J\), the sum of \(2^{i-1}\) is
\(2^{K-2}+2^{K-4}+\cdots\), stopping before the first negative exponent.
It equals \((2^K-1)/3\) for even \(K\) and \((2^K-2)/3\) for odd \(K\),
which is \(s_K\) in both cases, including the empty sum for \(K=1\).
Thus \(D\) is the value in~\eqref{eq:main}.

First query all of \(P\). The reader now knows the widths
\[
 \Delta_i=a_{i+1}-a_{i-1}\quad(i\in J\setminus\{T\}),\qquad
 \Delta_T=1-a_K.
\]
They sum to \(1\) for even \(K\) and \(1-a_1\) for odd \(K\).
Consequently,
\begin{equation}\label{eq:omit}
 d=\min_{i\in J}\frac{\Delta_i}{b_i}
 \le \frac{\sum_{i\in J}\Delta_i}{\sum_{i\in J}b_i}\le D .
\end{equation}
Leave a minimizing block unread, breaking ties in a fixed order.
In the second round query every other member of \(J\). This uses
\(|P|+|J|-1=K\) queries.

Omitting \(T\) leaves just one run of cost \(d\). Otherwise, any
additional run lies beyond \(K+1\), where even the full unit range costs
at most
\begin{equation}\label{eq:residual}
 r=2^{-(K+1)}V(m-1)<D .
\end{equation}
Indeed, with \(C=2^{-K}V(m)\), monotonicity gives \(r\le C/2\), while
\[
 \frac{C}{D}=1+\frac{s_K}{2^K}\frac{V(m)}{V(1)}
 < 1+\frac{2}{3}.
\]
By Lemma~\ref{lem:run}, the loss is at most \(\max\{d,r\}\le D\).
In particular, any member of \(P\) can be queried first.

\begin{example}\label{ex:six}
For \(n=6\), \(K=4\) and a deterministic slot, read \(a_2,a_4\), then
two of \(a_1,a_3,a_5\). Here \(D=3/440\). We can omit a query whenever
its observed width is within the permitted width.
\[
 \renewcommand{\arraystretch}{1.2}
 \begin{array}{c|ccc}
 \text{Query to omit} & a_1 & a_3 & a_5\\ \hline
 \text{Observed width} & a_2 & a_4-a_2 & 1-a_4\\
 \text{Permitted width } D b_i & 3/55 & 12/55 &40/55
 \end{array}
\]
Both rows sum to one, so at least one query can be omitted. Price
\(a_6\) is never queried. When \(a_5\) is observed, the remaining
uncertainty about \(a_6\) costs at most \(1/256\).
\end{example}

\sectionbreakifneeded
\subsection{A matching lower bound}
The same alternating sum arises from a path with vertex weights
\(b_1,\ldots,b_K,b_T\). A set of vertices is independent if it contains
no two consecutive vertices. For any nonnegative weights
\(u_1,\ldots,u_K,u_T\) on this path, write \(M_j\) for the largest
weight of an independent set in the first \(j\) vertices. Index the
last vertex by \(K+1\), so \(u_{K+1}=u_T\). With \(M_{-1}=M_0=0\),
\begin{equation}\label{eq:dp}
 M_j=\max\{M_{j-1},M_{j-2}+u_j\},\qquad 1\le j\le K+1 .
\end{equation}
This splits the possibilities according to whether the last vertex is
included. For \(u=b\) the unique maximizing set is \(J\). Indeed, a
maximizer must contain the last vertex, since otherwise one could add
it or replace its lighter predecessor. Repeating on the path shorter
by two proves uniqueness. Thus \(M_{K+1}=1/D\).

\begin{lemma}\label{lem:profile}
Give each vertex weight \(u_i=b_i\) or \(u_i=0\), and suppose
\(M=M_{K+1}>0\). There is a sorted list \(x\) with the following
property. If a reader on \(x\) misses any block of positive weight,
two lists consistent with its observations force worst loss at least
\(1/M\).
\end{lemma}

\begin{proof}
Set \(x_0=0\), \(x_i=M_{i-1}/M\) for \(1\le i\le K\), and
\(x_i=1\) for \(K+1\le i\le n+1\). This list is nondecreasing by
\eqref{eq:dp}. For each \(1\le i\le K\) we have
\[
 x_{i+1}-x_{i-1}\ge\frac{M_i-M_{i-2}}{M}\ge\frac{u_i}{M},
 \qquad
 1-x_K=\frac{M-M_{K-1}}{M}\ge\frac{u_T}{M}.
\]
At \(i=K\), the first inequality uses \(M_K\le M\).
If a block of positive weight is missed, keep the list fixed outside
that block and set all entries inside it to its lower or upper endpoint.
Both completions give exactly the same observations. Even revealing
all entries outside the block would leave a run of width at least
\(b_i/M\) for the missed vertex \(i\). Lemma~\ref{lem:run} gives the
claim.
\end{proof}

A query anywhere in \(T\) meets the tail block. With \(u=b\), any
\(K\) queries still miss at least one of the \(K+1\) disjoint blocks. Lemma~\ref{lem:profile} therefore gives the lower
bound \(D\). The constructed list fixes a transcript, and the loss is
forced by a pair of its completions.

Finally, suppose a reader starts outside \(P\). Set the weight of the
block containing its first query to zero in \eqref{eq:dp}, leaving the
loss function unchanged. That vertex belongs to the unique maximizing
set \(J\), so the new maximum \(M'\) is strictly below \(1/D\).
It is positive because \(K\ge1\). The first query meets the zero-weight
block, leaving at most \(K-1\) queries for \(K\) positive-weight blocks.
The lemma now forces regret at least \(1/M'>D\). This proves the
assertion about first queries and completes Theorem~\ref{thm:main}.

\subsection{Strictly increasing lists}
The values in Theorem~\ref{thm:main} are unchanged if ties are forbidden.
For a fixed query set and a strictly increasing list, every consistent
completion is a limit of strictly increasing completions, by taking
convex combinations with the list itself. For any slot rule the expected
loss at a fixed threshold is continuous in the completion. Thus the
conditional value remains the right side of \eqref{eq:run}. This expression is continuous
in the observed prices for each fixed query set. Its minimum over the
finitely many sets of size \(K\) is therefore continuous too. At the
list in Lemma~\ref{lem:profile} with \(u=b\) that minimum is at least
\(D\). Approximating this list by strictly increasing ones gives the
same lower bound as a supremum, irrespective of how the reader selects
its queries. The same argument, applied to the list for \(M'\) and to the
query sets containing the given first index, shows that the possible
first queries of optimal readers are unchanged as well.

\sectionbreakifneeded
\section{How much does adaptation buy?}\label{sec:comparison}

For deterministic slots, let \(N(n,K)\) denote the minimum regret when
the query set is fixed in advance. For \(2\le K<n\), let \(B(n,K)\)
be the regret of querying the first \(K-2\) prices and then using an
optimal two-query strategy on the remaining list, rescaled to its
known range. In the case of zero range any remaining queries suffice.

\begin{proposition}\label{prop:gain}
For \(1\le K<n\) the unique optimal fixed query set is
\(\{1,\ldots,K\}\). With \(m=n-K\), the two benchmarks satisfy
\[
 N(n,K)=2^{-K}U(m),\qquad
 \frac1{B(n,K)}=\frac{2^K}{U(m)}+\frac{2^{K-2}}{U(1)}
 \quad(K\ge2).
\]
For \(2\le K<n\),
\[
 \frac{A(n,K)}{N(n,K)}>\frac9{13},\qquad
 \frac{12}{13}<\frac{A(n,K)}{B(n,K)}\le1.
\]
Equality \(A=B\) holds exactly for \(K=2,3\) in this range. Both
lower bounds are approached as \(K\) and \(n-K\) tend to infinity.
\end{proposition}

\begin{proof}
A fixed set leaves a fixed collection of runs. Any chosen run can
have width one by setting the earlier observed prices to zero and
the later ones to one. The first \(K\) positions leave only a tail
of cost \(2^{-K}U(m)\). Every other set misses a rank at most \(K\),
so some run can cost at least \(2^{-(K-1)}U(1)>2^{-K}U(m)\).

For the second benchmark, the remaining interval has width at most
one, and exactly one when the first \(K-2\) prices are zero. On these
inputs every normalized tail is feasible. The weight scaling therefore
gives \(B(n,K)=2^{-(K-2)}A(m+2,2)\), as claimed.

Put \(u=U(m)/U(1)\) and \(v=s_K/2^K\). Theorem~\ref{thm:main} gives
\[
 \frac A N=\frac{1}{1+uv},\qquad
 \frac A B=\frac{1+u/4}{1+uv}.
\]
Here \(u<4/3\) and \(1/4\le v<1/3\), with \(v=1/4\) only for
\(K=2,3\). Both ratios are nonincreasing in each variable and strictly
decreasing in \(v\). Substituting the limiting values \(4/3\) and
\(1/3\) yields the bounds and the limits.
\end{proof}

For \(K=1\) we have \(s_1=0\), so \(A(n,1)=N(n,1)\) and adaptation saves
nothing. Hence \(4/13\) is the supremum of the fractional saving
\(1-A/N\) over all \(1\le K<n\), and it is not attained. The argument for
fixed sets uses only that \(V\) is increasing and \(V(m)<2V(1)\).
For deterministic queries and a randomized slot, the best fixed set
has regret \(N^*=2^{-K}U^*(m)\). Put \(u^*=2(1-2^{-m})\) and
\(v=s_K/2^K\). Then \(1-A^*/N^*=u^*v/(1+u^*v)<2/5\), with limit
\(2/5\) as both \(K\) and \(m=n-K\) grow. For either slot rule and
\(2\le K<n\), one round of deterministic queries cannot attain the
minimax regret, and two rounds can. Here a round is a batch of queries chosen before any of its answers
is seen. One batch is a fixed set, which is strictly worse because
\(s_K>0\).
With a deterministic slot, adapting only the last two queries already
saves a limiting fraction of \(1/4\), since \(B/N=1/(1+u/4)\). With the same limit convention,
randomizing only the slot gives
\[
 \frac{A^*}{A}
 =\frac{1/U(m)+v/U(1)}{1/U^*(m)+v/U^*(1)}
 \longrightarrow \frac{6+8/3}{8+16/3}=\frac{13}{20}.
\]
For one unread price, \eqref{eq:main} reduces to
\(A(n,n-1)=1/[8(2^{n-1}+s_{n-1})]\).
The two adaptive strategies with deterministic slots first differ at
\(K=4\), as the following examples illustrate.
\[
 \renewcommand{\arraystretch}{1.15}
 \begin{array}{cc|cccc}
 n & K & N\ \text{(fixed)} & B\ \text{(last two)} & A\ \text{(adaptive)}
       & A^*\ \text{(random slot)}\\ \hline
 3 & 2 & 1/32  & 1/40  & 1/40  & 1/80\\
 4 & 2 & 3/80  & 3/104 & 3/104 & 3/176\\
 5 & 4 & 1/128 & 1/160 & 1/168 & 1/336\\
 6 & 4 & 3/320 & 3/416 & 3/440 & 3/752
 \end{array}
\]

\sectionbreakifneeded
\section{Randomizing the queries}\label{sec:random}

The reader and slot rule may now share a random seed independent of
\((a,t)\). All queries still precede the revelation of \(t\). Let \(A^\circ(n,K)\)
be the infimum of \(\sup_{a,t}\E c_a(j,t)\) over such strategies, where,
for each fixed pair \((a,t)\), the queries and the slot are measurable
functions of the seed.

\begin{theorem}\label{thm:random}
For every \(1\le K<n\),
\[
 \frac{A^*(n,K)}{K+1}\le A^\circ(n,K)<A^*(n,K).
\]
\end{theorem}

\begin{proof}
Set \(V=U^*\) and \(D=A^*(n,K)\).
For the lower bound, run any randomized reader on the list \(x\)
of Lemma~\ref{lem:profile} with \(u=b\). Each seed misses at least
one of the \(K+1\) blocks. Some fixed block is therefore missed with
probability \(p\ge1/(K+1)\). Take its two endpoint completions and
fix \(t\) at the midpoint of its range. For each seed missing that
block on \(x\), both completions give the same queries, answers and slot.

Let the block have width \(\Delta\) and total weight \(w\).
For a common slot, each entry in the block is misplaced by \(\Delta/2\)
on exactly one completion. The combined loss is at least \(w\Delta/2\).
By construction, the block costs \(w\Delta/4\ge D\) with a randomized
slot. Averaging over seeds gives combined expected loss at least
\(2pD\), so one fixed completion costs at least \(pD\).

\smallskip\noindent\emph{Strict improvement.}
Let \(R\) be the two-round reader of Section~\ref{sec:proof}, with
the randomized slot from Lemma~\ref{lem:run}. When the expected loss of \(R\) is close to \(D\), the price at rank \(K\)
is almost predictable. A second reader can spend that query elsewhere.

Write \(L_R(a,t)\) for the expected loss of \(R\) on a fixed input.
By \eqref{eq:residual} we can choose \(\delta>0\) with
\(\delta<D-r\) and \(r+\delta/(2D)<D\).
Suppose \(L_R(a,t)>D-\delta\). Since \(L_R\le\max\{d,r\}\),
\eqref{eq:omit} implies \(\Delta_i>(D-\delta)b_i\) for every \(i\in J\).
The quantities \(\Delta_i-(D-\delta)b_i\) are positive and sum to
at most \(1-(D-\delta)/D=\delta/D\). In particular,
\[
 |a_K-\zeta|\le\delta/D,\qquad \zeta=1-Db_T ,
\]
because \(\Delta_T=1-a_K\) and \(b_T\le1/D\). This estimate also
covers \(K=1\), when \(\zeta=0\).

A second reader \(S\) queries \(1,\ldots,K-1\) and \(K+1\).
It treats \(a_K\) as \(\zeta\) and clips the other prices to preserve order,
forming the auxiliary list
\[
 a'_i=\min\{a_i,\zeta\}\ (i<K),\qquad a'_K=\zeta,\qquad
 a'_i=\max\{a_i,\zeta\}\ (i>K).
\]
Its observations determine the first \(K+1\) entries of \(a'\).
Using only these entries, \(S\) applies Lemma~\ref{lem:run} to the
remaining tail. On \(a'\) its expected loss is at most \(r\).
Since \(a\) is sorted, \(\|a'-a\|_\infty\le |a_K-\zeta|\).
For any slot and threshold,
\[
 |c_a(j,t)-c_{a'}(j,t)|
 \le \sum_{i=1}^n\lambda_i |a_i-a'_i|
 \le \tfrac12\|a-a'\|_\infty.
\]
Thus on every input with \(L_R>D-\delta\), the expected loss of
\(S\) is at most \(r+\delta/(2D)=D-\eta\), where
\(\eta=D-r-\delta/(2D)>0\) does not depend on \((a,t)\).

Choose \(S\) with probability \(\varepsilon\) and \(R\) otherwise.
On the preceding inputs, the expected loss is at most \(D-\varepsilon\eta\).
On all other inputs it is at most
\((1-\varepsilon)(D-\delta)+\varepsilon/2\), since every loss is
bounded by \(1/2\). For \(0<\varepsilon<\min\{1,2\delta\}\) both
bounds are strictly below \(D\), uniformly in \((a,t)\).
\end{proof}

Revealing the entire query policy before the adversary chooses the
input would eliminate the gain in Theorem~\ref{thm:random}. Suppose the
adversary learns which deterministic query policy was drawn before
choosing \((a,t)\), while the slot draw remains private. The value
is then \(A^*(n,K)\). Each disclosed policy faces
the lower bound of Theorem~\ref{thm:main} for deterministic queries, and an
optimal deterministic query policy with a randomized slot attains it.

\sectionbreakifneeded
\begin{example}[Two prices]\label{ex:two}
With just one query, elementary bounds give
\[
 \frac1{40}\le A^\circ(2,1)\le\frac1{36}<\frac1{32}=A^*(2,1).
\]
With probability \(8/9\) read \(a_1\) and use the optimal randomized
slot. Otherwise read \(a_2\) and choose slot \(2\) if \(a_2<t\),
slot \(1\) otherwise. When \(a_1\ge t\), only the second rule can
lose, at most \(1/4\). When \(a_1<t\), only the first can lose, at
most \(1/32\) in expectation. Including the selection probabilities
gives \(1/36\) in either case.

For the lower bound, fix \(t=1/2\) and assign masses \(2/5,2/5,1/5\)
to \((0,0),(0,1),(1,1)\), respectively. Reading \(a_1\) leaves the
first two lists indistinguishable and costs at least
\((2/5)(1/16)=1/40\) on average. Reading \(a_2\) leaves the last two
indistinguishable and costs at least \((1/5)(1/8)=1/40\).
In each case the two lists differ in just the hidden entry, which
must be misplaced on one of them. Averaging over the reader's random
choices preserves this lower bound.
\end{example}

\begin{proposition}\label{prop:two}
The value \(A^\circ(2,1)=0.025356\ldots\) is the real root of
\(63280z^3-4624z^2+116z-1\). It is attained by reading \(a_1\) with
probability \(32z=0.8114\ldots\)
\end{proposition}

\begin{proof}
Let \(p\) be the probability of reading \(a_1\), and fix \(0<t<1\).
For \(t=0\) and \(t=1\) slots \(0\) and \(2\) have zero loss. The slot may
depend on the query through the seed, so all slot probabilities below are
conditional on the query.
If \(a_1<t\) is read, choose slot \(2\) with probability \(\alpha\)
and slot \(1\) otherwise. If \(a_2\ge t\) is read, choose slot \(1\)
with probability \(\beta\) and slot \(0\) otherwise. In the other two
cases a zero-loss slot is known. For \(\alpha,\beta\) depending only on
\(t\), the loss on any list is at most the loss on whichever of
\((0,0),(0,1),(1,1)\) has the same entries below \(t\). These losses are
\[
 \tfrac18p(1-\alpha)t,\qquad
 \tfrac18p\,\alpha(1-t)+\tfrac14(1-p)(1-\beta)t,\qquad
 \tfrac14(1-p)\beta(1-t).
\]
Conversely, on these lists the only ambiguous observations are
\(a_1=0\) and \(a_2=1\). Given the former, slot \(0\) is dominated
by slot \(1\). Given the latter, slot \(2\) is dominated by slot \(1\).
Thus the same two probabilities describe an optimal rule on the
three lists. The least possible maximum \(y\) of the three numbers
is the value for given \(p\) and \(t\).
Adding \((1-t)/t\) times the first number and \(t/(1-t)\) times the third
to the second eliminates \(\alpha\) and \(\beta\), and gives
\(y\ge G_p(t)\) with
\[
 G_p(t)=\frac{t(1-t)}{1-t+t^2}
   \left(\frac{p(1-t)}8+\frac{(1-p)t}4\right).
\]
Using only the first two lists, or only the last two, gives
\(y\ge pt(1-t)/8\) and \(y\ge(1-p)t(1-t)/4\). Conversely, let \(y_0\) be the
largest of these three bounds and take the smallest \(\alpha\ge0\) and
the largest \(\beta\le1\) that keep the first and third numbers at most
\(y_0\). To check the middle loss, first suppose \(\alpha>0\) and
\(\beta<1\). The first and third losses then equal \(y_0\), so the
weighted sum above gives the desired bound by \(y_0\ge G_p(t)\).
If only \(\alpha>0\) holds, use \(y_0\ge pt(1-t)/8\).
If only \(\beta<1\) holds, use \(y_0\ge(1-p)t(1-t)/4\).
Otherwise the middle loss vanishes.
Hence
\[
 A^\circ(2,1)=\min_p\max\Bigl\{\max_tG_p(t),\ \frac p{32},\
 \frac{1-p}{16}\Bigr\}.
\]
Let \(\Gamma(p)=\max_{0\le t\le1}G_p(t)\), which is continuous by joint
continuity on the compact square. We have
\(\Gamma(4/5)\ge G_{4/5}(2/5)=12/475>1/40\).
For \(0<t<1\),
\[
 G_1(t)\le\frac{1-t}{32(1-t+t^2)}<\frac1{32}.
\]
The endpoint values are zero, so \(\Gamma(1)<1/32\). Thus some
\(p_0\in(4/5,1)\) satisfies \(\Gamma(p_0)=p_0/32\). In particular,
\((1-p_0)/16<p_0/32\).

For \(0\le t\le1/3\), we have \(G_p(t)\le G_1(t)\le G_1(1/3)=1/42\),
since \(t(1-t)^2\) is nondecreasing there and \(1-t+t^2\) decreases.
As \(p_0/32>1/40\), every maximizer \(t_0\) at \(p_0\) lies in
\((1/3,1)\). At that threshold the coefficient of \(p\) in \(G_p(t_0)\)
is strictly negative. Decreasing \(p\) from \(p_0\) therefore raises
\(G_p(t_0)\), while increasing \(p\) raises \(p/32\). This proves
optimality and uniqueness of the query probability.

Set \(z=p_0/32\). The polynomial
\[
 (1-t+t^2)(G_{32z}(t)-z)
 =(12z-1/4)t^3+(1/4-17z)t^2+5zt-z
\]
is cubic since \(p_0>4/5\). It vanishes at the interior maximum
\(t_0\) and has a double root there. Its discriminant is
\(-z(63280z^3-4624z^2+116z-1)/16\). Since \(z>0\), the cubic
in parentheses vanishes. Its discriminant is \(-10976000\), so
it has exactly one real root.
\end{proof}

\section{Discussion}

The weights in \eqref{eq:cost} serve two purposes. They make the reciprocals in
\eqref{eq:b} increase along the path, and they make the residual cost
after querying the first tail price smaller than the target regret.
The first property identifies the alternating set of blocks. The
second lets a single query stand for the entire tail in the upper
bound. Determining how far the two-round strategy extends to more
slowly decreasing weights would clarify the role of these conditions.

For randomized queries, Theorem~\ref{thm:random} gives a strict
improvement without determining the optimal distribution of queries.
Proposition~\ref{prop:two} settles only the case \(n=2\), \(K=1\).
A quantitative question is how the ratio \(A^\circ/A^*\) behaves
when both the query budget and the number of unread prices grow.

\section*{Computational checks}
For \(2\le n\le6\) and \(1\le K<n\), we used the profile from
Lemma~\ref{lem:profile} with \(u=b\) and both endpoint completions
of each block. For each slot rule, we restricted the adversary to
these lists and the corresponding forcing thresholds. We solved
each finite game by backward induction from the loss function
using exact rational arithmetic. All 30 restricted values matched
Theorem~\ref{thm:main}. Restricting the adversary gives lower bounds
only and need not preserve the set of optimal first queries.

Using Lemma~\ref{lem:run}, we also evaluated the two-round reader on
the same witness lists and on all sorted lists with entries in
\(\{0,1/4,1/2,3/4,1\}\) for the same \(n,K\) and slot rules.
None of the 3,868 evaluations, including repeats, exceeded the bound.
The proof gives the general upper bound. The supplementary program
\texttt{check\_reading.py} reproduces both checks.

\section*{Use of artificial intelligence}
Anthropic's Claude and OpenAI's ChatGPT and Codex contributed to
the mathematics, computation and writing. Claude developed the initial
proof. ChatGPT contributed the comparison with fixed queries and the
two-round construction. Codex extended the construction to both slot
rules and simplified the proof for randomized queries. ChatGPT also
supplied a proof of the two-price value. The proof of
Proposition~\ref{prop:two} uses Claude's argument with Codex's
analysis of the maximizing threshold.

\end{document}